\documentclass[fleqn,usenatbib]{mnras}

\def\bm#1{\ensuremath{\mathchoice{\mbox{\boldmath$\displaystyle#1$}}
{\mbox{\boldmath$\textstyle#1$}}
{\mbox{\boldmath$\scriptstyle#1$}}
{\mbox{\boldmath$\scriptscriptstyle#1$}}}}
\usepackage{cuted}

\usepackage{xcolor}

\definecolor{mpgteal}{RGB}{0, 90, 95}
\definecolor{changepurple}{RGB}{142, 68, 173} 
\definecolor{myblack}{RGB}{0,0, 0} 

\newcommand{\revv}[1]{\textcolor{myblack}{#1}}

\usepackage{lipsum}
\usepackage{subcaption}         
\usepackage{lscape}             
\usepackage{placeins}           

\usepackage{nicefrac}
\usepackage{journals}
\usepackage{mathtools}
\usepackage{placeins}

\title[Hot Jupiter MHD]{Self-consistent Magnetic Forces and Nonlinear Induction in Hot Jupiter Atmospheres}

\author[W. Dietrich \& P. N. Wulff]{Wieland Dietrich,$^1$\thanks{E-mail: dietrichw@mps.mpg.de}
Paula N. Wulff,$^{2,3}$ \\
$^{1}$Max-Planck-Institut für Sonnensystemforschung, Justus-von-Liebig-Weg 3, 37073, Göttingen, Germany \\
$^{2}$ Department of Earth, Planetary, and Space Sciences, University of California, Los Angeles (UCLA), CA 90095, USA \\
$^{3}$ Laboratoire Lagrange, Observatoire de la C\^{o}te d’Azur, CNRS, Universit\'{e} Côte d’Azur, Nice, France}

\date{Accepted XXX. Received YYY; in original form ZZZ}

\pubyear{202X}

\begin{document}
\label{firstpage}
\pagerange{\pageref{firstpage}--\pageref{lastpage}}
\maketitle


\begin{abstract}
Hot Jupiter atmospheric dynamics are strongly influenced by magnetic effects depending on equilibrium temperature. This study uses three-dimensional anelastic simulations to explore the transition from weak magnetic induction to strongly nonlinear magnetohydrodynamic (MHD) coupling. The models vary electrical conductivity to represent equilibrium temperatures of 1000–2000 K with imposed planetary dipole strengths of 2.5–10 G.
Results show that above 1500 K, magnetic feedback suppresses coherent zonal circulation, enhances meridional motions, and increases flow non-axisymmetry. Across this transition, azimuthal flows shrink from 10 km/s to 2 km/s, while induced horizontal fields reach 100 G. This transition occurs at lower temperatures when the internal field is stronger than Jupiter’s. Below 1800 K, the induced azimuthal field aligns well with classical shear-induction scaling when using the magnetically modified zonal velocity.
Above 1800 K, the scaling overpredicts the field as it approaches nonlinear saturation and becomes less sensitive to the planetary dipole. At these temperatures, the nonlinear stratospheric induction process becomes self-sustained and independent of electrical conductivity or internal field strength.
Component-resolved electrical currents and Lorentz forces demonstrate the importance of self-consistent current closure and significant radial and meridional magnetic forcing beyond conventional zonal-drag prescriptions. Finally, total Ohmic dissipation increases toward saturation, whereas heating deposited at greater depths peaks near 1700 K and subsequently decreases. This depth dependence explains the apparent difference between increasing total atmospheric dissipation and the deep-heating maximum reported in previous studies.
\end{abstract}

   \maketitle

\section{Introduction} \label{sec:intro}

Hot Jupiters (HJs) are giant exoplanets orbiting close to their
host stars, typically in synchronous rotation. Their permanent
dayside irradiation drives vigorous atmospheric circulation
\citep{Showman2002}. At sufficiently high temperatures,
thermal ionization of alkali metals renders the
atmosphere electrically conducting \citep{Kumar2021}, causing atmospheric winds to interact electromagnetically with the planetary magnetic field.

This magnetic coupling occurs in the stably stratified
weather layer where the intense stellar radiation is absorbed and thus above the deep convective zone, where the interior magnetic field is generated by thermal convection powered dynamo process. Hence in the weather layer atmospheric winds
can induce additional magnetic fields and electrical currents,
experience Lorentz-force feedback, and dissipate energy
through Ohmic heating. At sufficiently strong coupling,
atmospheric flows may even sustain magnetic fields
independently of the imposed planetary field
\citep{Batygin2010,Perna2010b,Rogers2017,Dietrich2022,
Boening2025}. The considered pressures range corresponds to the irradiative time scale is comparable to the advective time scale between 10mbar and 1 bar \citep{Iro2005}. Further\revv{,} we assume that resistive single-fluid MHD models provide an appropriate description of this moderately dense, collisionally coupled atmospheric layers. At even lower pressures, Hall drift, ambipolar diffusion, and multifluid effects may become
important \citep{Lavvas2014, Bloecker2026}.

Early models represented magnetic feedback through
prescribed drag laws acting primarily on the zonal
circulation \citep{Perna2010a,Perna2010b}.
These parametrizations have subsequently been incorporated
into hot-Jupiter general circulation models (GCMs)
to investigate magnetic wind braking, thermal phase
curves, and Doppler signatures
\citep{Rauscher2013,Komacek2016,Beltz2022,
Kennedy2025,Christie2025,Bloecker2026}.
Recent observations have also been interpreted using
magnetic-drag models to constrain atmospheric magnetic
fields \citep{Seidel2026}.
Although increasingly sophisticated implementations
account for the geometry of the imposed field and
three-dimensional flow \citep{Christie2025},
such prescriptions do not evolve the induced magnetic
field self-consistently by actually solving the induction equation.

Three-dimensional atmospheric MHD simulations
demonstrate that this distinction becomes important
for sufficiently irradiated planets. Following the
first self-consistent atmospheric models of
\citet{RogersShowman2014}, \citet{Rogers2014} showed
that magnetic feedback becomes dynamically significant
above approximately $1400$--$1500\,\mathrm{K}$,
modifying and sometimes reversing the zonal flow.
They also demonstrated strong nonlinear induction,
time-variable circulation, and substantial errors
in simplified estimates of electrical currents
and Ohmic dissipation. At still higher temperatures,
self-sustained atmospheric dynamo action has been
investigated by \citet{Rogers2017,Boening2025}.
Complementary shallow-water MHD studies have
identified mechanisms for magnetically induced
changes in atmospheric circulation and hotspot
offsets \citep{Hindle2019,Hindle2021}, while
recent non-ideal MHD calculations have explored
the additional effects of Hall drift and ambipolar
diffusion \citep{Soriano-Guerrero2025}.

These studies establish the importance of magnetic
induction and feedback, but several aspects of the
transition to strongly coupled atmospheric MHD
remain insufficiently characterized. In particular,
how does the circulation redistribute among its
velocity components and change its spatial
organization? How accurately does classical
shear-induction scaling describe the induced field
once magnetic feedback modifies the generating
flow, and when does the field cease to depend
strongly on the imposed planetary dipole?
Finally, how do the three-dimensional current
and Lorentz-force systems relate to the vertical
distribution of Ohmic dissipation?

The electrical current is governed by the generalized
Ohm's law, which in resistive MHD takes the form
\begin{equation}
\bm{j}
=\sigma\left(\bm{E}+\bm{u}\times\bm{B}\right)
=\sigma\left(-\nabla\Phi+\bm{E}_{\rm ind}
+\bm{u}\times\bm{B}\right),
\label{eqOhmlaw}
\end{equation}
where $\sigma$ is the electrical conductivity,
$-\nabla\Phi$ and $\bm{E}_{\rm ind}$ are the
electrostatic and inductive contributions to the
electric field, respectively. Because
$\nabla\cdot\bm{j}=0$ in the quasi-neutral,
low-frequency limit, the motional term
$\bm{u}\times\bm{B}$ alone does not generally
determine the electrical current.

Combining Ohm's law with Faraday's law yields,
for uniform electrical conductivity, the
induction equation 
\begin{equation}
\frac{\partial\bm{B}}{\partial t}
=\nabla\times(\bm{u}\times\bm{B})
+\frac{1}{\mu_0\sigma}\nabla^2\bm{B}.
\label{eqInd}
\end{equation}
The Lorentz force follows from
$\bm{F}_{\rm L}=\bm{j}\times\bm{B}$, where
$\bm{j}=\mu_0^{-1}\nabla\times\bm{B}$.
The simultaneous evolution of the magnetic field
and atmospheric flow therefore captures the
nonlinear interaction between induction and
Lorentz-force feedback.

Simplified magnetic-drag prescriptions instead
approximate the current through
$\bm{j}_{\rm md}\approx
\sigma(\bm{u}\times\bm{B}_{\rm int})$, where \revv{$\bm{B}_{\rm int}$} represents the internal magnetic fields \revv{generated} by the convection-driven dynamo.
For predominantly zonal flow $u_\phi$, across the radial
component of an internal dipole field, this leads to
\begin{equation}
\bm{F}_{\rm md}
\simeq
-\sigma u_\phi(B_r^{\rm int})^2\bm{e}_\phi,
\end{equation}
corresponding to an effective zonal braking force, where we use the subscript "md" to denote magnetic drag.
Although useful as a reduced description,
this approximation cannot reproduce the full
self-consistent current and Lorentz-force geometry.

In this study, we investigate these processes
using three-dimensional anelastic MHD simulations
of an irradiation-driven Hot Jupiter atmosphere.
By varying electrical conductivity over conditions
corresponding to equilibrium temperatures of
$1000$--$2000\,\mathrm{K}$ and imposing magnetic
dipole strengths of $2.5$--$10\,\mathrm{G}$,
we examine the transition from weak induction
to nonlinear magnetic coupling. We quantify
the redistribution and axisymmetry of atmospheric
flows and induced magnetic fields, test classical
shear-induction scaling across different imposed
dipole strengths, and compare self-consistent
currents and Lorentz forces with reduced
approximations. Finally, we distinguish total
Ohmic dissipation from the energy deposited
at depth, enabling a direct qualitative comparison
with previous atmospheric MHD studies.

\section{Numerical model}
\label{sec:model}

We use the three-dimensional, fully nonlinear, anelastic
MHD model implemented in the pseudospectral code MagIC
\citep{Gastine2012, Schaeffer2013}. The numerical formulation,
irradiation-driven atmospheric forcing, background
stratification, and boundary conditions are described
in detail by \citet{Dietrich2025,Boening2025}.
Here we summarize the parameters and diagnostics
specific to the present study.

The model consists of a thin
(\revv{$r_i/r_o=0.85$}), stably stratified
spherical shell subjected to planetary rotation
and permanent dayside irradiation.
We adopt a planetary radius
$R_{\rm p}=1.25\,R_{\rm J}$ and a rotation
period of three days, corresponding to a rotation rate of
$\Omega_{\rm p}=2.42\times10^{-5}\,\mathrm{s^{-1}}$.
The background stratification and thermal forcing are fixed
for all models and are inherited from the hydrodynamic
reference models of \citet{Dietrich2025}.
\revv{The nondimensional control parameters are the Ekman
number $E=10^{-4}$, measuring the relative importance of
viscous and rotational effects, the Prandtl number
$Pr=0.1$, relating viscous to thermal diffusivity,
the Rayleigh number $Ra=10^9$, characterising the strength
of the thermal forcing, and the ratio of the Brunt--V\"ais\"al\"a
frequency to the rotation rate $N/\Omega \approx 100$,
quantifying the strength of the stable stratification.
As discussed in \citet{Dietrich2025}, numerical constraints
require enhanced diffusivities compared to realistic
Hot Jupiter atmospheres.}

We vary the magnetic coupling through the electrical
conductivity $\sigma$, which is prescribed uniformly
within each simulation. The conductivity sequence
follows the temperature-dependent estimates of
\citet{Kumar2021} and represents nominal equilibrium
temperatures between $1000$ and $2000\,\mathrm{K}$.
The conductivity increases from
$3.38\times10^{-7}\,\mathrm{S\,m^{-1}}$
at $1000\,\mathrm{K}$ to
$7.78\times10^{-2}\,\mathrm{S\,m^{-1}}$
at $2000\,\mathrm{K}$.
\revv{The magnetic Prandtl number
$Pm=\nu/\lambda=\mu_0\sigma\nu$ is varied by changing
the magnetic diffusivity $\lambda$ while keeping the
kinematic viscosity $\nu$ fixed.
The values of $Pm$ listed in Table~\ref{tab:parameters} are the numerical input values. A realistic atmospheric magnetic Prandtl number would be considerably smaller owing to the much lower molecular viscosity.}

The atmosphere is threaded by an axisymmetric
planetary dipole imposed through the lower
magnetic boundary condition. The reference
sequence uses an internal dipole strength of
$B_{\rm int}=5\,\mathrm{G}$, while additional
sequences with $B_{\rm int}=2.5$ and
$10\,\mathrm{G}$ allow us to examine the
dependence of magnetic feedback and induction
on the imposed field strength. \revv{Since the magnetic field is nondimensionalised
by $\sqrt{\rho_o\Omega_{\rm p}/\sigma}$, the
nondimensional amplitude of the imposed dipole
increases with electrical conductivity, while its
dimensional strength remains fixed within each
sequence.} The magnetic
field evolves self-consistently within the
atmospheric shell, including the induced
magnetic perturbations and their feedback
on the circulation through the Lorentz force. \revv{At both boundaries, the magnetic field is
matched to a potential field, thereby assuming a
current-free region below the simulated atmospheric
shell. The mechanical boundary conditions are stress-free.}

For the conversion to physical units, we adopt
a reference pressure of $p_o=10\,\mathrm{mbar}$,
a reference density
$\rho_o=1.8\times10^{-4}\,\mathrm{kg\,m^{-3}}$,
and a specific gas constant
$R_{\rm spec}=3743\,\mathrm{J\,kg^{-1}\,K^{-1}}$,
following \citet{Dietrich2025}.
\revv{We assume a perfect gas with a polytropic
background state of index $m=2$.
The pressure increases by approximately two orders
of magnitude across the spherical shell, from
$p_o=10\,\mathrm{mbar}$ to $p_i\simeq1\,\mathrm{bar}$.
The corresponding temperature and density contrasts
are $T_i/T_o\simeq4.5$ and $\rho_i/\rho_o\simeq21$,
respectively, yielding an inner boundary density of
$\rho_i\simeq3.8\times10^{-3}\,\mathrm{kg\,m^{-3}}$.
The conductivity values adopted from \citet{Kumar2021}
are evaluated at a density of
$10^{-7}\,\mathrm{g\,cm^{-3}}$,
comparable to the density at the outer boundary
of our model. Although the electrical conductivity
in realistic atmospheres depends on both density and
temperature, we neglect its spatial variations to
isolate the effects of increasing magnetic coupling.}
\revv{At fixed temperature, the electrical conductivity in the weakly ionised regime decreases approximately as $\sigma\propto\rho^{-1/2}$, corresponding to a radial decrease by a factor of about five across our numerical domain. This decrease would impede radial current penetration and partly motivates our choice of an insulating inner boundary. However, an increase in temperature towards the planetary interior may reverse this trend.}
The normalised pressure coordinate $p/p_o$
is used to characterise the vertical
distribution of Ohmic dissipation.
For this normalisation, the pressure thresholds
$p/p_o=3$, $10$, and $30$ correspond to
approximately $30$, $100$, and $300\,\mathrm{mbar}$,
respectively.

The simulations employ horizontal resolutions
of up to $1024\times512$ grid points in
longitude and latitude, with $73$ radial
grid points. This resolution allows us to
capture the non-axisymmetric flow and magnetic
structures developing in the strongly coupled
regime. Each simulation is integrated beyond
its initial transient before time-averaged
diagnostics are evaluated. The solutions
at the highest temperatures remain
strongly time-dependent and are therefore
characterized by their statistical properties.

To distinguish atmospheric induction from
the imposed planetary magnetic field,
we decompose the total field as
\begin{equation}
\bm{B}=\bm{B}_{\rm int} + \bm{b},
\label{eq:field_decomposition}
\end{equation}
where $\bm{B}_{\rm int}$ denotes the
prescribed dipole extrapolated upwards through the modeled shell as a potential field following 
\begin{equation}
\bm{B}_{\rm int} = B_{dip} \left( \frac{r_i}{r}\right)^3 \left(\cos \theta \, \hat{\bm{e}}_r + \frac{1}{2} \sin \theta \, \hat{\bm{e}}_\theta \right) \ .
\end{equation}

Thus $\bm{b}$ refers only to the induced magnetic perturbation.

\begin{table}
\centering
\caption{
Electrical conductivity $\sigma$ and the corresponding
numerical input parameters, magnetic Prandtl number
$Pm$ and nondimensional dipole amplitude $B_{\rm dip}$,
as functions of the nominal equilibrium temperature.
The dimensional dipole strength is fixed at 5 G.
}
\label{tab:parameters}
\begin{tabular}{rrrr}
\hline
$T_{\rm eq}$ [K] &
$\sigma$ [S\,m$^{-1}$] &
$B_{dip}$ &
$Pm$ \\
\hline
1000 & $3.38\times10^{-7}$ & $4.40\times10^{-3}$ & $3.43\times10^{-7}$ \\
1100 & $3.32\times10^{-6}$ & $1.38\times10^{-2}$ & $3.37\times10^{-6}$ \\
1200 & $2.23\times10^{-5}$ & $3.58\times10^{-2}$ & $2.26\times10^{-5}$ \\
1300 & $1.12\times10^{-4}$ & $8.01\times10^{-2}$ & $1.13\times10^{-4}$ \\
1400 & $4.46\times10^{-4}$ & $0.160$ & $4.52\times10^{-4}$ \\
1500 & $1.48\times10^{-3}$ & $0.291$ & $1.50\times10^{-3}$ \\
1600 & $4.19\times10^{-3}$ & $0.491$ & $4.25\times10^{-3}$ \\
1700 & $1.04\times10^{-2}$ & $0.774$ & $1.06\times10^{-2}$ \\
1800 & $2.30\times10^{-2}$ & $1.15$ & $2.33\times10^{-2}$ \\
1900 & $4.49\times10^{-2}$ & $1.60$ & $4.55\times10^{-2}$ \\
2000 & $7.78\times10^{-2}$ & $2.11$ & $7.89\times10^{-2}$ \\
\hline
\end{tabular}
\end{table}

\section{Results}
We initiate the numerical models from a hydrodynamic reference model, integrate through transients until a steady or statistically steady state is reached. \revv{The reference model exhibits the typical, nearly
axisymmetric equatorial prograde jet characteristic of
the superlaminar regime identified by \citet{Dietrich2025}.} To obtain robust time-averaged diagnostics we further integrate the models over several hundred rotation periods or a significant fraction of the viscous diffusion time.

\subsection{Atmospheric flow and magnetic-field structure}
\label{sec:flow}

\begin{figure*}
    \centering
    \includegraphics[width=\textwidth]
    {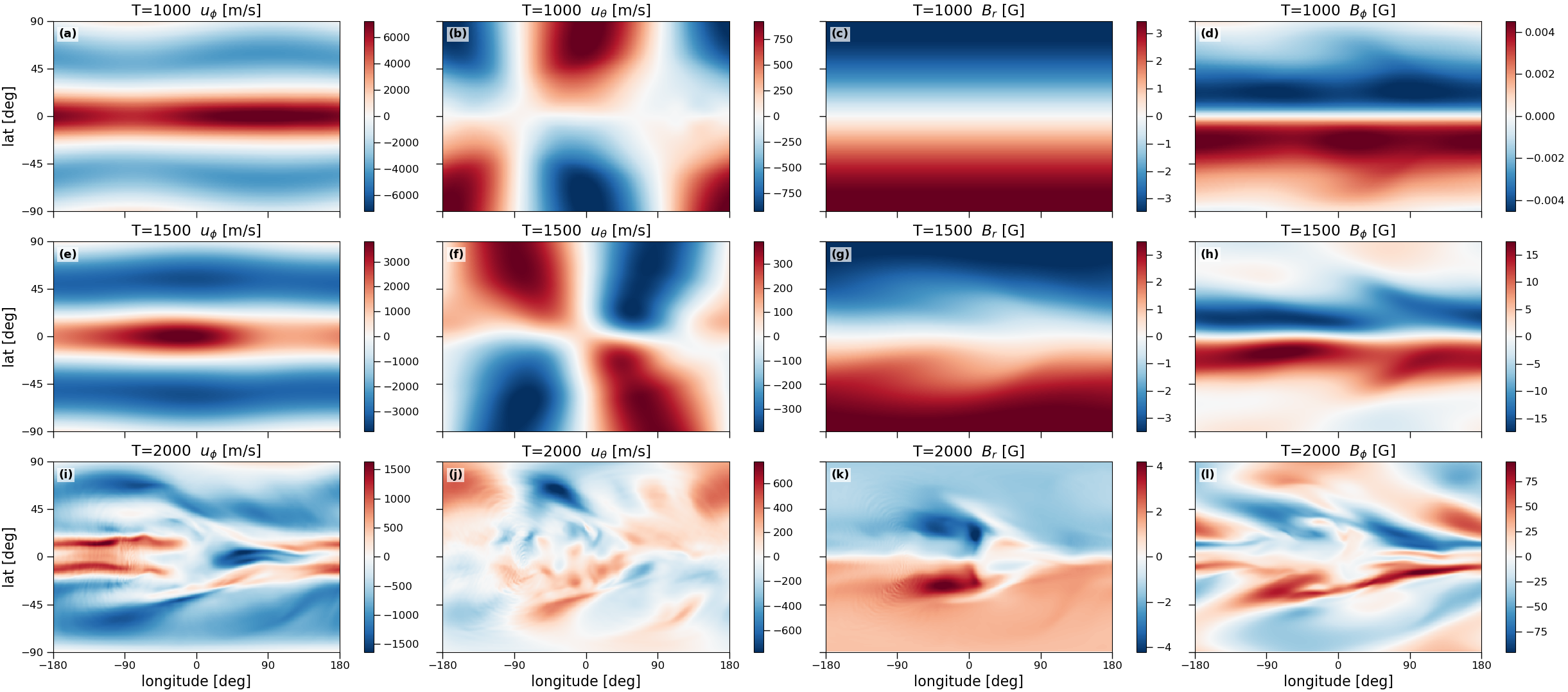}
    \caption{
    Instantaneous azimuthal and latitudinal velocities
    ($u_\phi$, $u_\theta$) and radial and azimuthal magnetic-field
    components ($B_r$, $B_\phi$) at $r/r_o=0.944$.
    Rows correspond to $T=1000$, $1500$, and $2000\,\mathrm{K}$,
    respectively. The imposed dipole is retained in $B_r$,
    whereas $B_\phi$ is entirely induced.
    }
    \label{fig_flow_field_surface}
\end{figure*}

We first examine the spatial structure of the atmospheric
circulation and magnetic field using three representative
models at $T=1000$, $1500$, and $2000\,\mathrm{K}$.
Fig.~\ref{fig_flow_field_surface} shows instantaneous
horizontal velocities and magnetic-field components
on a spherical surface at $r/r_o=0.944$, corresponding
to approximately ten times the reference pressure
at the outer boundary.

At $T=1000\,\mathrm{K}$, the circulation is dominated
by a smooth, nearly axisymmetric eastward equatorial
jet. The latitudinal velocity exhibits the characteristic
day--night circulation, with equatorward and poleward
motions in different longitudinal regions.
Magnetic feedback is negligible, and the radial
magnetic field remains close to the imposed dipole.
The induced azimuthal field is weak and exhibits
a nearly axisymmetric structure associated with
shearing of the imposed field.

At $T=1500\,\mathrm{K}$, magnetic induction becomes
dynamically important. Lorentz-force feedback
reduces the azimuthal velocity, while the induced
azimuthal field is substantially amplified.
Longitudinal distortions and localized structures
begin to appear in both magnetic-field components,
indicating departures from the weak-induction regime.
Nevertheless, the circulation remains relatively
coherent compared with the hottest models.

At $T=2000\,\mathrm{K}$, the flow and magnetic
field exhibit a qualitatively different morphology.
The coherent equatorial jet is strongly reduced
and develops fragmented, filamentary structures.
The latitudinal flow becomes more localized,
with substantial non-zonal motions beneath and
around the substellar region.
The magnetic field also develops pronounced
non-axisymmetric structures and sharp gradients.
In particular, localized radial-field perturbations
substantially distort the imposed dipole, while
the induced azimuthal field reaches local
amplitudes of order $100\,\mathrm{G}$.
The high-temperature solution is strongly
time-dependent, illustrating the transition
to a fragmented nonlinear MHD state.

\begin{figure*}
    \centering
    \includegraphics[width=\textwidth]
    {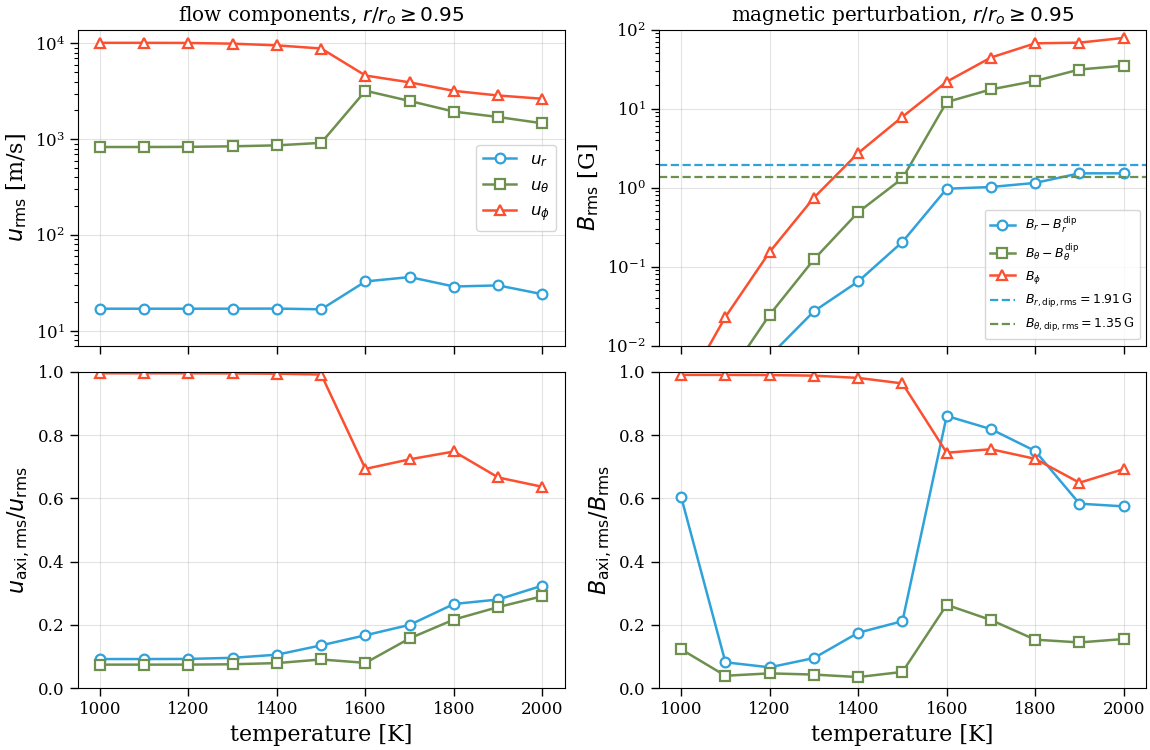}
    \caption{
    Temperature dependence of the rms velocity and
    induced magnetic-field components in the upper
    atmosphere ($r/r_o\geq0.95$).
    Top left: rms velocity components
    $u_r$, $u_\theta$, and $u_\phi$.
    Top right: rms magnetic perturbations
    $b_r=B_r-B_r^{\rm dip}$,
    $b_\theta=B_\theta-B_\theta^{\rm dip}$,
    and $b_\phi=B_\phi$.
    Dashed lines indicate the rms radial and
    latitudinal components of the imposed dipole.
    Bottom panels: ratios of axisymmetric to total
    rms amplitudes for the corresponding velocity
    and magnetic-field components.
    All quantities are averaged over time and
    the indicated radial domain.
    }
    \label{fig_flow_field_comps}
\end{figure*}

To quantify these changes, Fig.~\ref{fig_flow_field_comps}
shows the time-averaged rms velocity and induced
magnetic-field components as functions of temperature.
The analysis is restricted to the upper atmosphere, $r/r_o \ge 0.95$, where the strongest circulation and magnetic-field variations occur and which most closely corresponds to the pressure levels probed by atmospheric observations. Thermal phase curves primarily constrain the photospheric circulation through hotspot offsets and day–night temperature contrasts, while high-resolution spectroscopy probes winds through Doppler shifts and line broadening in similarly low-pressure atmospheric layers. 
To isolate atmospheric induction, we subtract
the imposed dipolar background field. Since the imposed dipole is purely poloidal,
$b_\phi=B_\phi$.

At low temperatures, the circulation is strongly
dominated by the azimuthal velocity, reaching
approximately $10\,\mathrm{km\,s^{-1}}$ in the
upper shell. The latitudinal velocity is about
an order of magnitude smaller, while radial
motions remain comparatively weak.
As magnetic coupling increases, the zonal
velocity decreases substantially, whereas
the latitudinal velocity increases markedly,
particularly around $T\simeq1600\,\mathrm{K}$.
At higher temperatures, the two horizontal
velocity components become comparable in
amplitude, demonstrating that magnetic
feedback redistributes atmospheric motion
rather than uniformly suppressing it.

The induced magnetic field undergoes an equally
pronounced transition. At low temperatures,
all perturbation components remain small.
With increasing conductivity, the azimuthal
field is strongly amplified, accompanied
by substantial growth of the induced
latitudinal component.
Above approximately $1600\,\mathrm{K}$,
$b_\theta$ exceeds the corresponding rms
component of the imposed dipole by more
than an order of magnitude.
The induced radial component remains
comparatively weak in rms amplitude,
reaching values of order $1\,\mathrm{G}$
at high temperatures, comparable to
but generally smaller than the imposed
radial field.
However, the spatial maps in
Fig.~\ref{fig_flow_field_surface}
demonstrate that local radial perturbations
can be substantially stronger than suggested
by their global rms amplitude.

The lower panels of Fig.~\ref{fig_flow_field_comps}
quantify the axisymmetry of the flow and
induced magnetic field. For each vector
component $q_i$, we define
\begin{equation}
f_{{\rm axi},i} =
\frac{
\left\langle
\overline{q_i}^{\,2}
\right\rangle^{1/2}
}{
\left\langle
q_i^2
\right\rangle^{1/2}
},
\end{equation}
where the overbar denotes longitudinal averaging
and the brackets denote averaging over the
selected volume and simulation time.

The azimuthal flow is almost entirely axisymmetric
up to approximately $1500\,\mathrm{K}$.
At higher temperatures, its axisymmetric
rms fraction decreases substantially,
reaching approximately $0.6$--$0.7$
in the hottest models.
The radial and latitudinal velocities
remain predominantly non-axisymmetric
throughout the sequence, although their
axisymmetric contributions increase somewhat
with magnetic coupling.
Thus, the loss of the coherent zonal
circulation coincides with the increasing
importance of non-zonal atmospheric motion.

Interestingly, the induced magnetic-field
components show different symmetry properties.
The azimuthal perturbation is nearly
axisymmetric in the weak-induction regime,
but its axisymmetric fraction decreases
significantly above approximately $1500\,\mathrm{K}$.
The induced latitudinal field remains
predominantly non-axisymmetric, whereas
the induced radial field develops a
substantial axisymmetric contribution
at intermediate temperatures.
Even in the hottest models, the magnetic
perturbations therefore retain appreciable
component-dependent large-scale organization
despite the fragmented atmospheric circulation.

Together, Figs.~\ref{fig_flow_field_surface}
and \ref{fig_flow_field_comps} demonstrate
that the transition to strong magnetic
coupling involves both a redistribution
of velocity amplitudes and a qualitative
change in the spatial organization of the
flow and induced magnetic field.
The coherent zonal circulation is strongly
suppressed, but substantial three-dimensional
motions persist, while the induced field
develops strong horizontal components
and locally significant radial perturbations.

\revv{The consequences of the decreasing flow axisymmetry
for the circulation at the morning and evening
terminators are examined in the following section.}

\subsection{Atmospheric circulation at the terminators}

\begin{figure*}
    \centering
    \includegraphics[width=\textwidth]
    {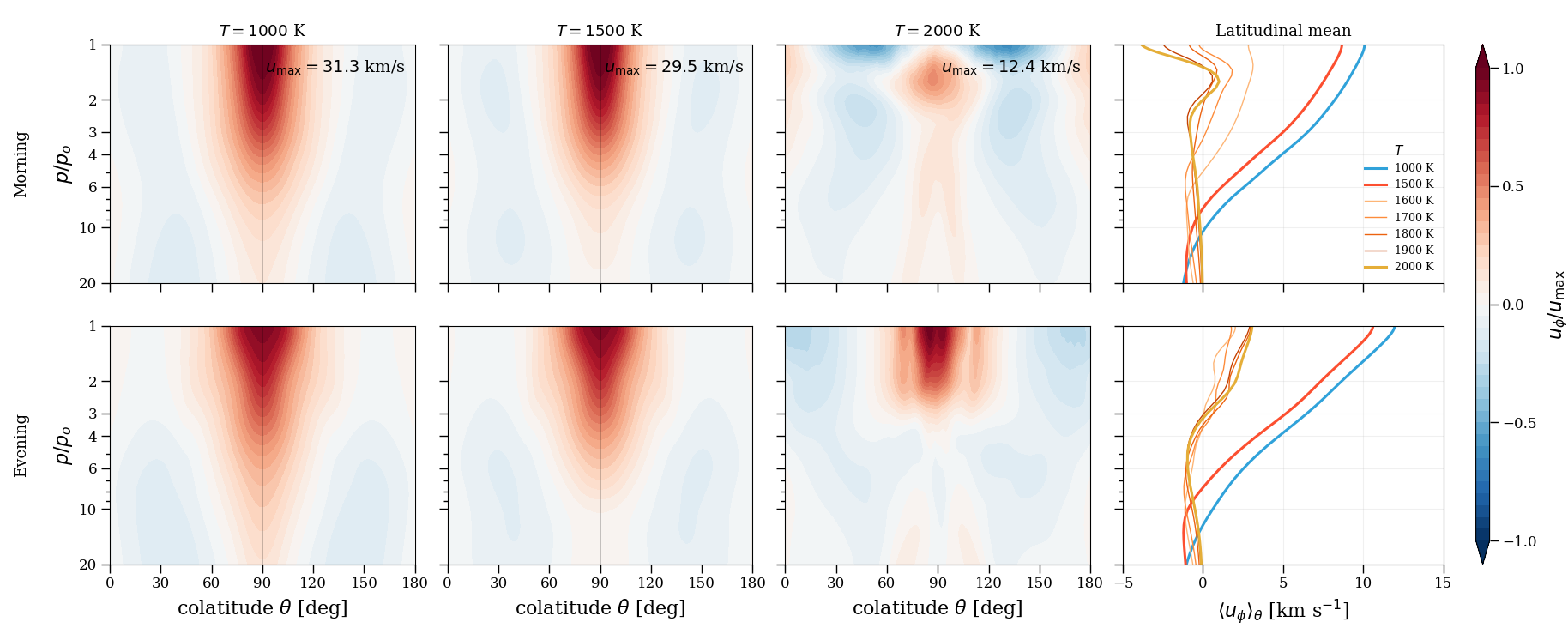}
    \caption{Time-averaged azimuthal velocity at the morning
(top) and evening (bottom) terminators as a function of
colatitude and pressure. For each temperature, the velocity
is normalised by the maximum absolute velocity $u_{\max}$
across both terminators, ensuring the same colour scale
for both limbs. Rightmost panels: latitudinally averaged
zonal velocity in physical units as a function of pressure
for selected temperature models.}
    \label{fig:terminator}
\end{figure*}

\revv{Recent high-resolution transmission spectroscopy provides increasingly detailed constraints on the atmospheric circulation at the terminators of hot Jupiters. In particular, the observations of \citet{Seidel2026} probe pressures between 1 and 100 mbar, with the contribution function peaking at approximately 30 mbar. Our numerical domain thus covers a substantial part of the observationally relevant pressure range, although it does not extend to the lowest pressures probed.}

\revv{The decreasing axisymmetry of the atmospheric
circulation is of particular relevance for the
interpretation of winds inferred from transmission
spectroscopy. To investigate how nonlinear magnetic
feedback modifies the circulation at the morning
and evening terminators, Fig.~\ref{fig:terminator}
shows the time-averaged azimuthal velocity as a
function of colatitude and pressure.}

\revv{At $T=1000$ and $1500$ K, both terminators are
characterised by a pronounced equatorial prograde jet,
which decreases in amplitude with depth and exhibits
only a modest morning--evening asymmetry, consistent
with the predominantly axisymmetric circulation.
At $T=2000$ K, however, magnetic feedback not only
reduces the amplitude of the zonal flow but also
qualitatively alters its spatial structure.
In particular, the morning terminator exhibits
retrograde flow in the upper atmosphere away from
the equator, while a pronounced but vertically
confined prograde equatorial jet persists at the
evening terminator.}

\revv{The latitudinally averaged velocity profiles
(rightmost panels) further illustrate the progressive
reduction of the zonal flow and the emergence of
a pronounced morning--evening asymmetry.
For temperatures exceeding $1600$ K, the mean
zonal flow in the upper atmosphere at the morning
terminator becomes retrograde.}

\subsection{Scaling with internal field strength}
\label{sec:fieldscaling}

The strength of magnetic feedback depending on the imposed planetary field
has been investigated in previous MHD studies. In particular,
\citet{Rogers2014} demonstrated that stronger imposed fields can
suppress or reverse the zonal circulation, while the resulting
winds and Ohmic dissipation exhibit a nonlinear dependence on
field strength. Here we examine how the imposed dipole affects
both the onset of magnetic braking and the subsequent amplification
of the induced azimuthal field.

In addition to the reference sequence with $B_{\rm int}=5\,\mathrm{G}$,
we consider imposed dipole strengths of $2.5$ and $10\,\mathrm{G}$.
For each sequence, we calculate the rms azimuthal velocity
$u_{\phi,\mathrm{rms}}$ and the corresponding magnetic Reynolds
number
\begin{equation}
Rm_\phi = \mu_0 \sigma u_{\phi,\mathrm{rms}} L,
\end{equation}
where $L = 0.15\,R$, with $R$ being the radius.
The classical shear-induction estimate then reads
\begin{equation}
B_{\phi,\mathrm{ind}} \sim Rm_\phi B_{\rm int}.
\label{eq:induction_scaling}
\end{equation}
Unlike an estimate based on the hydrodynamic wind speed,
this formulation uses the velocity of each MHD simulation
and therefore already accounts for the suppression of
zonal flow by magnetic feedback.

\begin{figure}
    \centering
    \includegraphics[width=\columnwidth]{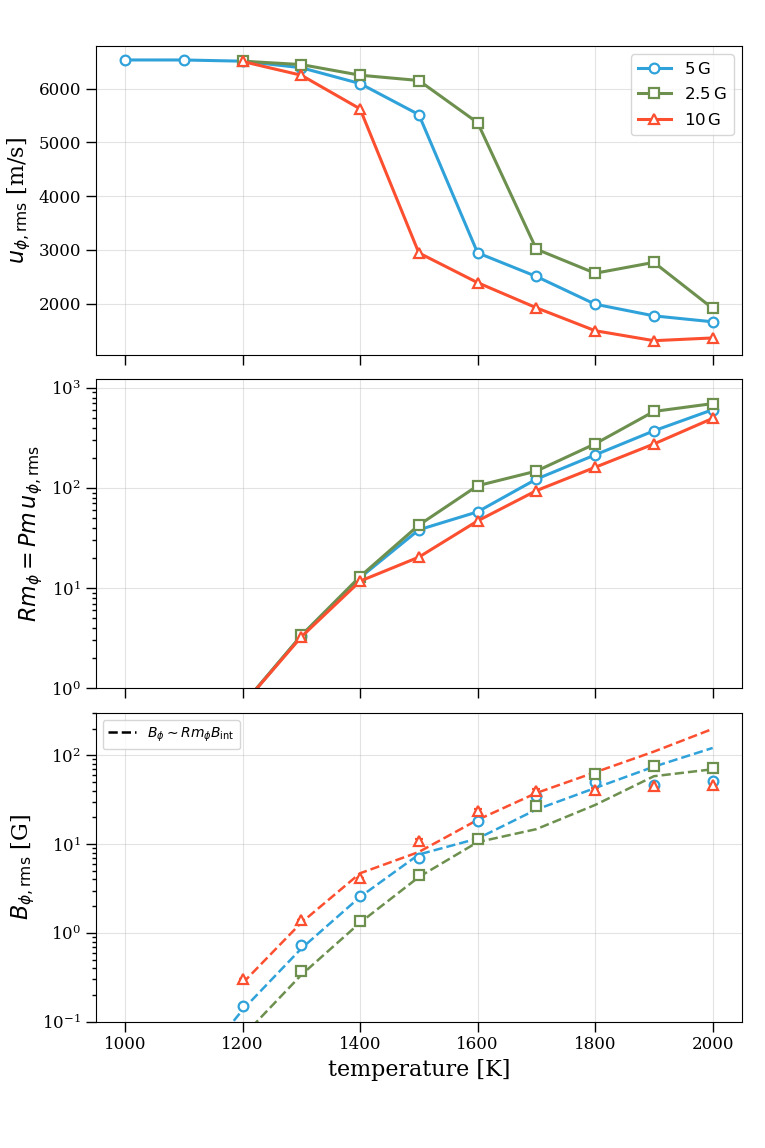}
    \caption{
    Dependence on imposed dipole strength ($2.5$, $5$, and
    $10\,\mathrm{G}$). Top: rms azimuthal velocity
    $u_{\phi,\mathrm{rms}}$. Middle: magnetic Reynolds number
    $Rm_\phi$ calculated from the corresponding zonal velocity.
    Bottom: rms induced azimuthal field $B_{\phi,\mathrm{rms}}$
    (symbols and solid lines), compared with the classical
    shear-induction estimate $Rm_\phi B_{\rm int}$
    (dashed lines).
    }
    \label{figuphi_Bint}
\end{figure}

Fig.~\ref{figuphi_Bint} shows that stronger imposed fields
shift the onset of zonal-flow suppression to lower temperatures.
For $B_{\rm int}=10\,\mathrm{G}$, substantial magnetic braking
begins near $1500\,\mathrm{K}$, whereas the $2.5\,\mathrm{G}$
sequence retains stronger zonal winds to higher temperatures.
Nevertheless, $Rm_\phi$ continues to increase across all three
sequences because the increasing electrical conductivity
outweighs the reduction in the zonal velocity.

Remarkably, the classical induction estimate
$B_{\phi,\mathrm{ind}}\sim Rm_\phi B_{\rm int}$
reproduces the approximate amplitude and temperature dependence
of the simulated azimuthal field throughout much of the
intermediate-temperature regime. This agreement demonstrates
that shear-driven amplification of the imposed poloidal field
remains a useful description even after magnetic feedback has
substantially modified the generating flow. The key distinction
is that the estimate employs the actual MHD velocity rather
than assuming an unaffected hydrodynamic circulation.

The success of this scaling is consistent with the current
geometry discussed in Sect.~\ref{sec:currents}. In particular,
the dominant meridional current is closely related to radial
gradients of the induced azimuthal field,
\begin{equation}
j_\theta \simeq
-\frac{1}{\mu_0 r}
\frac{\partial(rB_\phi)}{\partial r},
\end{equation}
since longitudinal gradients of the radial magnetic field ($\partial_\phi B_r$) are
subdominant. In an induction--diffusion balance, the azimuthal
field is generated primarily by shear of the poloidal field.
Consequently, the same induction mechanism underlying
Eq.~\eqref{eq:induction_scaling} also contributes to the
dominant electrical-current component and the associated
Ohmic dissipation. Magnetic braking modifies the generating
flow, but does not immediately invalidate this reduced
description.

At the highest temperatures, however, the simulated
$B_{\phi,\mathrm{rms}}$ approaches saturation, whereas
$Rm_\phi B_{\rm int}$ continues to increase. The departure
is most pronounced for the stronger imposed fields.
In particular, the $5$ and $10\,\mathrm{G}$ sequences produce
nearly identical saturated azimuthal-field amplitudes,
although their classical induction estimates remain
substantially different. The $2.5\,\mathrm{G}$ sequence
reaches a somewhat larger field amplitude, indicating
that the saturated state is not completely independent
of the imposed dipole strength.

This transition coincides with the increasingly
non-axisymmetric circulation and strongly amplified
induced poloidal field discussed in the preceding sections.
In this regime, the induction geometry and relevant
length scales can no longer be represented adequately
by a single zonal-velocity-based magnetic Reynolds number.
Thus, the classical scaling captures much of the
shear-driven amplification, including the influence
of magnetic braking on the generating flow, but
does not predict the eventual nonlinear saturation
of the atmospheric magnetic field.

\subsection{Electrical current and Lorentz force}

To assess the validity of simplified magnetic-drag prescriptions, we
compare the self-consistent electrical current with three commonly
used approximations. As demonstrated by \citet{Rogers2014}, neglecting
the electric field can substantially overestimate electrical currents
and Ohmic dissipation. Here we extend this comparison to the
individual current and Lorentz-force components.

We consider four current formulations:
\begin{align}
\bm{j}_1 &= \frac{1}{\mu_0}\nabla\times\bm{B}
         = \sigma(\bm{u}\times\bm{B}+\bm{E}),\\
\bm{j}_2 &= \sigma(\bm{u}\times\bm{B}),\\
\bm{j}_3 &= \sigma(\bm{u}\times\bm{B}^{\rm int}),\\
\bm{j}_4 &= \sigma u_\phi B_r^{\rm int}\bm{e}_\theta .
\end{align}
The corresponding Lorentz forces are
\begin{align}
\bm{F}^{L}_1 &= \bm{j}_1\times\bm{B},\\
\bm{F}^{L}_2 &= \bm{j}_2\times\bm{B},\\
\bm{F}^{L}_3 &= \bm{j}_3\times\bm{B}^{\rm int},\\
\bm{F}^{L}_4 &= \bm{j}_4\times\bm{B}^{\rm int}
= -\sigma u_\phi(B_r^{\rm int})^2\bm{e}_\phi .
\label{eqMD}
\end{align}
These approximations successively neglect the electric field,
the induced magnetic field, and all but the current associated
with zonal flow across the radial dipole component.

\label{sec:currents}
\begin{figure*}
     \centering
     \includegraphics[width=\textwidth]{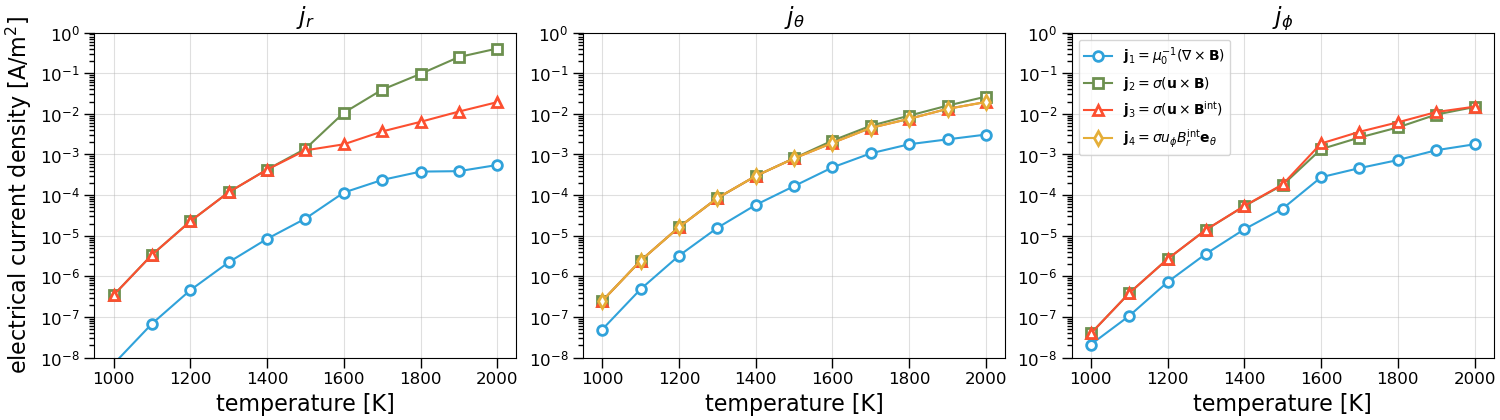}
     \includegraphics[width=\textwidth]{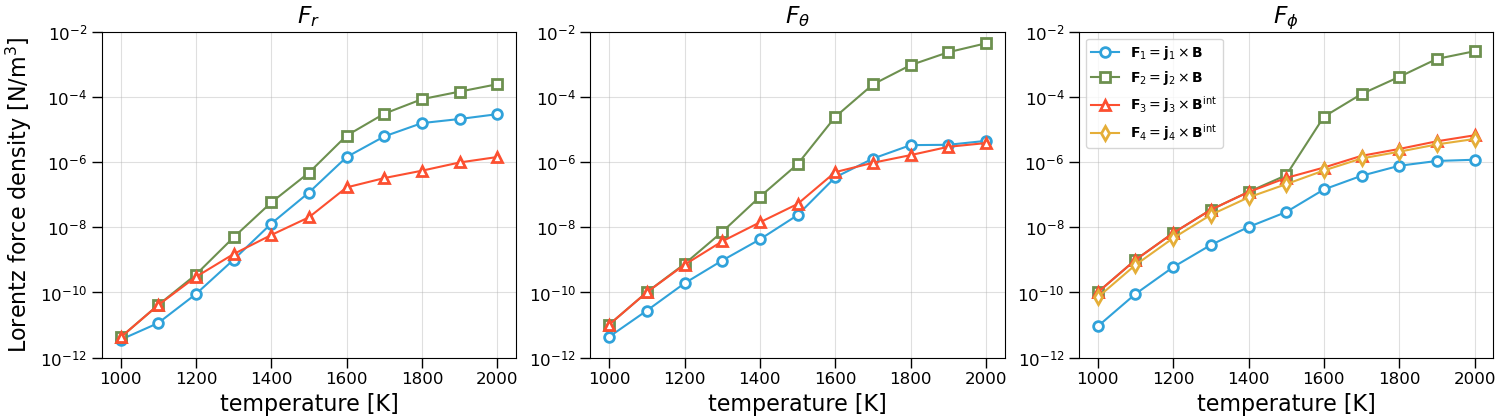}     \caption{Time-averaged rms components of the electrical current (upper panels) and Lorentz force (lower panels), comparing the self-consistent MHD solution with three simplified current prescriptions. Columns correspond to radial, meridional, and azimuthal components. The comparison illustrates the component-dependent importance of electric-field compensation and induced magnetic-field geometry.}
     \label{figcurrentrms}
\end{figure*}

Figure \ref{figcurrentrms} compares the time-averaged rms vector
components of the resulting currents and Lorentz forces.

The accuracy of the current approximations depends strongly
on the vector component. The radial current is particularly
sensitive to the electric field: even at low temperatures,
$j_{2,r}$ exceeds the self-consistent $j_{1,r}$ by approximately
an order of magnitude. Above $T\geq
1500\,\mathrm{K}$,
the separation between $j_{2,r}$ and $j_{3,r}$ also increases,
demonstrating the growing importance of induced magnetic
fields. In contrast, the dominant latitudinal current is
reproduced to within a factor of order unity by the simplified
prescriptions over much of the temperature range. The
azimuthal current increasingly deviates from these estimates
as magnetic induction becomes nonlinear.

The discrepancies are more pronounced for the Lorentz forces.
In particular, the radial force becomes the largest component
above approximately $1500\,\mathrm{K}$, while the latitudinal
force also grows substantially. Both components are absent
from the conventional zonal-drag prescription. Moreover,
using the imposed dipole alone substantially underestimates
the radial and latitudinal forces in the strongly coupled
regime, demonstrating the importance of the induced field
for the geometry of magnetic feedback.

The azimuthal force is the only component for which the
magnetic-drag approximation provides a reasonable
order-of-magnitude estimate over part of the parameter
range. Even here, however, it overestimates the true force
by approximately an order of magnitude at low temperatures
and by a smaller factor in the intermediate regime.
Conversely, the full-field motional estimate
$\bm{F}^{L}_2$ can exceed the self-consistent azimuthal
force by several orders of magnitude at high temperatures,
because it neglects the compensating electric field.

\begin{figure*}
     \centering
     \includegraphics[width=\textwidth]{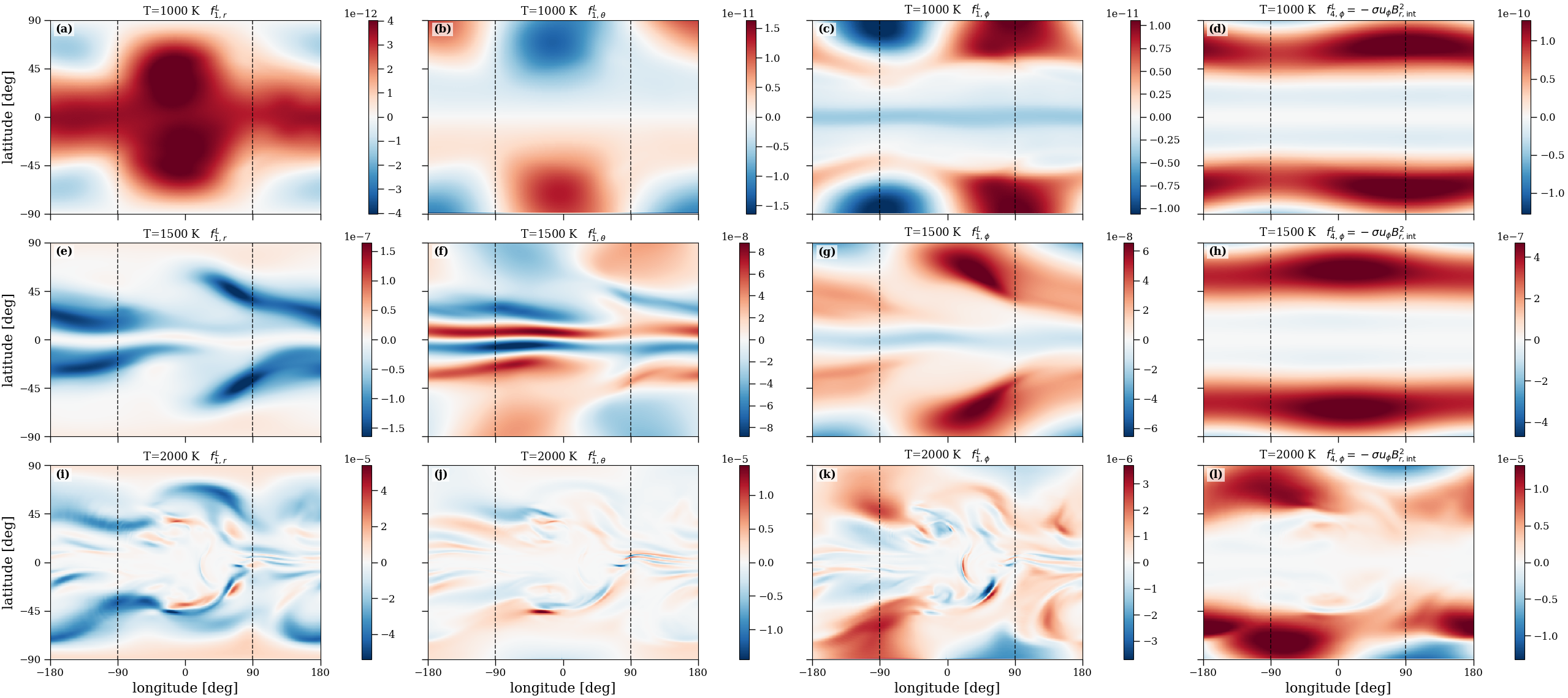}
     \caption{Snapshots of the vector components of the Lorentz force and the magnetic drag approximation on spherical surfaces for temperatures 1000K, 1500K and 2000K.}
     \label{fig:Lorentz_components}
\end{figure*}

\revv{To assess the validity of the magnetic-drag approximation beyond the globally averaged force amplitudes, Fig.~\ref{fig:Lorentz_components} shows instantaneous maps of the three components of the self-consistent Lorentz force density alongside the azimuthal magnetic-drag proxy for the three representative temperatures. At $T=1000$ K, the Lorentz-force components are comparatively smooth, with a largely axisymmetric structure at low latitudes and pronounced longitudinal variations towards the poles. While the azimuthal component shows some resemblance to the MD proxy at low latitudes, substantial differences emerge at higher latitudes, both in amplitude and sign. The MD proxy overestimates the peak azimuthal force by approximately one order of magnitude, even in this weak-induction regime, although magnetic forces remain dynamically negligible. At $T=1500$ K, the Lorentz force develops pronounced latitudinal banding, with the radial component becoming the strongest. The self-consistent azimuthal force exhibits considerably stronger longitudinal variations than the MD proxy, which retains its predominantly axisymmetric structure and overestimates the force amplitude. At $T=2000$ K, all three force components develop complex, filamentary structures associated with nonlinear magnetic induction. The radial and latitudinal components substantially exceed the azimuthal component in amplitude, while the latter bears little spatial resemblance to the MD proxy. In particular, at the morning and evening terminators (vertical dashed lines), the self-consistent Lorentz force exhibits pronounced latitudinal variations and local sign reversals that are not reproduced by the MD approximation. Thus, magnetic drag fails not only to capture the amplitude and three-dimensional geometry of the Lorentz force, but also the spatial distribution of its azimuthal component, even though the approximation is specifically designed to represent this component.}

Thus, although reduced drag prescriptions can approximate
selected aspects of zonal magnetic braking, they do not
recover the full three-dimensional Lorentz-force geometry.
In the strongly coupled regime, the increasing importance
of radial and latitudinal forces accompanies the
reorganization of atmospheric circulation and magnetic
induction discussed in the preceding sections.

\subsection{Ohmic dissipation}
\label{sec:ohmic}

Electrical currents dissipate magnetic energy into heat, and
Ohmic dissipation has been discussed as a possible contribution
to the inflated radii of hot Jupiters \citep{Batygin2010}.
We calculate the Ohmic power from the volume integral
\begin{equation}
P_{\Omega} =
\int_V \frac{\bm{j}^2}{\sigma(T)}\,dV .
\label{eq:ohmic_power}
\end{equation}

\begin{figure*}
    \centering
    \includegraphics[width=\textwidth]
    {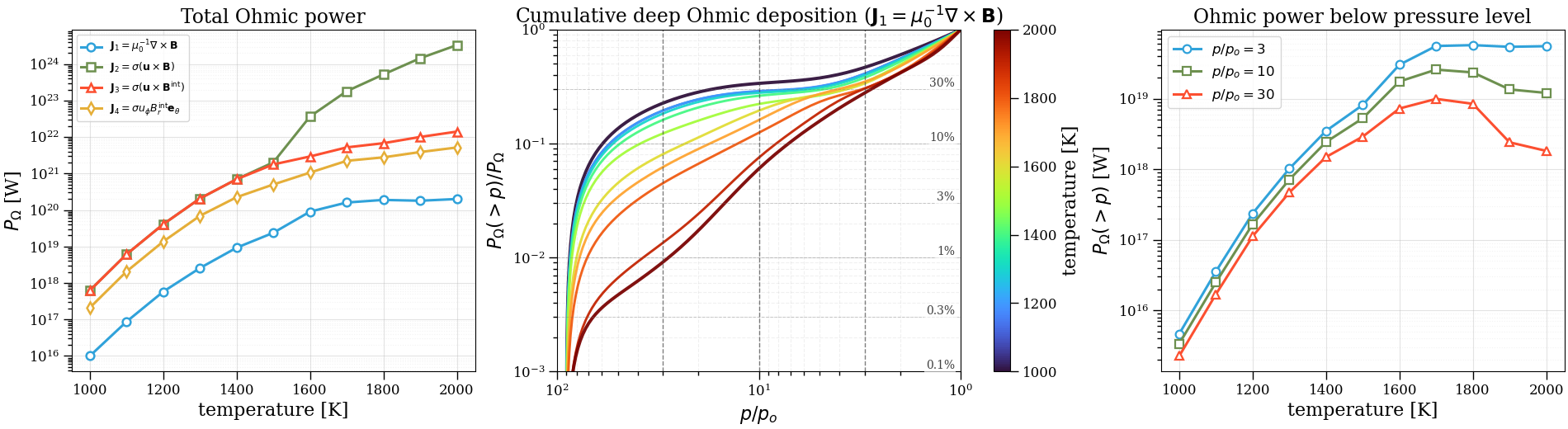}
    
   \caption{Ohmic dissipation as a function of temperature and depth.
Left: total Ohmic power obtained from the self-consistent current
$j_1$ and the simplified estimates $j_2$--$j_4$.
Middle: cumulative fraction of the self-consistent Ohmic power
deposited at pressures greater than $p$, normalised by the total
Ohmic power, with line colour indicating temperature.
Right: absolute Ohmic power deposited at pressures exceeding
three fixed thresholds, $p/p_o=3$, 10, and 30.
While the total Ohmic power approaches saturation at high
temperatures, the dissipation deposited at greater depths
reaches a maximum and subsequently decreases.    }
    \label{fig:ohmic_dissipation}
\end{figure*}

The left panel of Fig.~\ref{fig:ohmic_dissipation}
compares the total Ohmic power obtained from the four
current formulations introduced in
Sect.~\ref{sec:currents}.
Consistent with previous findings \citep{Rogers2014},
the local motional-current estimate
$\bm{j}_2=\sigma(\bm{u}\times\bm{B})$
substantially overestimates the self-consistent
dissipation, particularly in the strongly coupled
regime. Neglecting the induced field
($\bm{j}_3$) reduces this discrepancy but does
not recover the correct power. The reduced
magnetic-drag current $\bm{j}_4$ yields a
smaller integrated estimate, although its
closer agreement does not imply an accurate
representation of the three-dimensional
current or Lorentz-force geometry.

The self-consistent Ohmic power increases from
approximately $10^{16}\,\mathrm{W}$ at
$T=1000\,\mathrm{K}$ to $10^{19}\,\mathrm{W}$
at $1500\,\mathrm{K}$, before approaching
a saturated level of about
$2\times10^{20}\,\mathrm{W}$ above
$T\simeq1800\,\mathrm{K}$.
Thus, the strong increase in electrical
conductivity is eventually offset by
nonlinear changes in the atmospheric flow
and induced magnetic field, limiting the
growth of the total dissipated power.

The vertical distribution of dissipation
provides a different perspective.
We define the cumulative fraction of
Ohmic power deposited at pressures greater
than a given threshold $p$ as
\begin{equation}
f_{\Omega}(>p)= \frac{1}{ P_{\Omega,1} } \displaystyle\int_{V(>p)} \bm{j}_1^2/\sigma\,dV ,
\label{eq:ohmic_cumulative}
\end{equation}
where $V(>p)$ denotes the region with
pressures exceeding $p$.
The middle panel of
Fig.~\ref{fig:ohmic_dissipation}
shows that the relative contribution
from deeper layers decreases systematically
with increasing temperature.
In the cooler models, a substantial fraction
of the total dissipation occurs at large
pressures, whereas in the hottest models
the heating becomes increasingly concentrated
toward the outer part of the shell.

Importantly, this redistribution also
changes the temperature dependence of the
absolute power deposited at depth.
For fixed pressure thresholds, we calculate
\begin{equation}
P_{\Omega}(>p)=
f_{\Omega}(>p)\,P_{\Omega,1}.
\label{eq:ohmic_deep}
\end{equation}
As shown in the right panel of
Fig.~\ref{fig:ohmic_dissipation},
the power deposited below $p/p_o=3$
continues to increase before approaching
saturation. At greater depths, however,
the behaviour changes: dissipation below
$p/p_o=10$ and $30$ reaches a maximum
around $T\simeq1700\,\mathrm{K}$ and
subsequently decreases.
The decline becomes more pronounced
for the deeper pressure threshold.
Consequently, increasing atmospheric
conductivity does not necessarily lead
to increasing Ohmic heating at depth,
even when the total dissipation remains high.

This result clarifies the comparison with
\citet{Rogers2014}, who found a maximum
in the Ohmic power deposited below
$10\,\mathrm{bar}$.
Their diagnostic measures deep heating
rather than dissipation integrated over
the entire atmosphere. Our simulations
recover the same qualitative behaviour
when the integration is restricted to
sufficiently deep layers, although
differences in pressure coordinates,
atmospheric structure, and thermal forcing
prevent a direct quantitative comparison.
The apparent difference between a
saturating total Ohmic power and a peaked
deep-heating efficiency therefore arises,
at least in part, from the depth over
which the dissipation is integrated.

The turnover in deep heating occurs
near the temperature range where
magnetic feedback strongly reorganizes
the circulation and the induced field
approaches saturation. This suggests
a connection between nonlinear magnetic
feedback and the vertical redistribution
of dissipation. Establishing the detailed
mechanism, however, would require
identifying the current components and
magnetic-field gradients responsible
for the increasingly shallow heating.

\revv{The distribution of Ohmic dissipation at depth
may depend on the magnetic boundary condition at the
inner boundary. Coupling the atmospheric shell to a conducting interior
would provide a more realistic description of the
global current system \citep{Batygin2010}. The sensitivity of our results
to such a boundary condition remains to be investigated.}

\section{Discussion and conclusions}

We have investigated magnetic coupling in hot Jupiter atmospheres
using three-dimensional anelastic MHD simulations with varying
electrical conductivity and imposed planetary dipole strength.
The models span conditions representative of equilibrium
temperatures between $1000$ and $2000\,\mathrm{K}$ and reveal
a transition from weak induction to a strongly nonlinear MHD
regime. While several broad trends confirm earlier numerical
studies \citep{Rogers2014,Boening2025}, our results further
characterize how atmospheric circulation, magnetic induction,
and Ohmic dissipation change across this transition.

At low temperatures, the circulation is dominated by a coherent
eastward zonal jet with rms velocities of order
$10\,\mathrm{km s^{-1}}$, while magnetic feedback remains weak.
Above approximately 1400--1500 K, Lorentz forces increasingly
suppress this zonal circulation, reducing the rms azimuthal
velocity by roughly a factor of five to $2\,\mathrm{km s^{-1}}$
in the hottest models. The atmosphere does not, however,
become stagnant: meridional velocities are simultaneously
amplified to several $\mathrm{km s^{-1}}$, such that the two
horizontal velocity components become comparable in the
strongly coupled regime. Magnetic coupling therefore
reorganizes the circulation from a predominantly zonal state
into a strongly three-dimensional and increasingly
non-axisymmetric flow rather than uniformly damping
atmospheric motion.
\revv{The transition towards weaker and increasingly
time-dependent zonal circulation is qualitatively consistent
with the results of \citet{Rogers2014}, who also reported
reversals of the equatorial flow under strong magnetic coupling.
This behaviour contrasts with the prediction of
\citet{Batygin2013}, who found that magnetic coupling
to an axisymmetric planetary field favours axisymmetric
zonal circulation over dayside-to-nightside flows.
Our simulations suggest that this tendency does not
necessarily extend into the strongly nonlinear induction
regime, where the induced magnetic field substantially
exceeds the imposed field and magnetic feedback
promotes non-axisymmetric motions.}

The induced magnetic field undergoes an equally pronounced
transition. The azimuthal component grows from negligible
amplitudes in the weak-induction regime to several tens of
gauss in rms strength at high temperature, despite an imposed
planetary dipole of only 2.5--10 G; locally, $B_\phi$ reaches
amplitudes of order 100 G in the 2000 K model.
The induced meridional field also becomes substantially
stronger than the corresponding imposed dipole component,
whereas the radial perturbation remains comparatively weak
in its global rms amplitude, of order one G, although
significantly larger local perturbations occur.
Thus, the transition to strong atmospheric MHD is
characterized not only by wind braking, but by the generation
of atmospheric magnetic fields that can substantially exceed
the imposed planetary field in the horizontal components.
\revv{For comparison, \citet{Rogers2014} reported local
toroidal-field maxima of several hundred gauss, whereas
local maxima in our models reach amplitudes of order 100 G.
This contrast should not be interpreted as a difference
in saturation amplitude without accounting for the respective
spatial and temporal diagnostics.}

An important result concerns the scaling of magnetic
induction with the imposed internal field. Stronger dipoles
shift the onset of zonal-flow suppression to lower
temperatures, as expected from magnetic braking.
Nevertheless, the classical shear-induction estimate
$B_{\phi,\mathrm{ind}}\sim Rm_\phi B_{\rm int}$,
where $Rm_\phi$ is calculated using the actual
magnetically modified zonal velocity, reproduces
the induced azimuthal-field amplitude reasonably
well throughout much of the intermediate regime.
Thus, the suppression of the generating shear accounts
for an important part of the nonlinear feedback without
immediately invalidating the classical scaling.
For example, a 10 G imposed dipole already produces
strong zonal-flow suppression around 1500 K, whereas
the 2.5 G sequence retains substantially faster zonal
winds to higher temperatures.

At higher temperatures, however, the induced azimuthal
field approaches saturation while the shear-based
induction estimate continues to increase.
In particular, the $5$ and $10\,\mathrm{G}$ sequences
produce nearly identical high-temperature field
amplitudes, whereas the $2.5\,\mathrm{G}$ sequence
retains a somewhat stronger induced field. Despite these
different transition temperatures, the hottest models
converge toward zonal velocities of only
1--2 $\,\mathrm{km s^{-1}}$ and induced azimuthal fields
of several tens of gauss.
The saturated state therefore exhibits a substantially
weaker, but not entirely absent, dependence on the
imposed planetary dipole. This behaviour coincides
with the transition to fragmented and time-dependent
circulation, where the induction geometry can no longer
be characterized adequately by a single zonal-flow scale.
Such a regime is consistent with the conditions for
self-sustained atmospheric dynamo action discussed by
\citet{Rogers2017,Boening2025}.
\revv{While the atmospheric dynamo mechanism identified
by \citet{Rogers2017} relies on lateral variations
in electrical conductivity, the emergence of a
dynamo-like regime in our models with spatially
uniform conductivity suggests that nonlinear
induction may provide an alternative route towards
self-sustained atmospheric magnetic fields.}

The current and Lorentz-force analysis provides further
insight into the magnetic feedback. As previously
demonstrated by \citet{Rogers2014}, local motional-current
estimates can substantially overestimate the
self-consistent current and Ohmic dissipation because
they neglect electric-field contributions required
for current closure. Our component-wise comparison
shows that these discrepancies depend strongly on
direction. The dominant meridional current remains
closely associated with the shear-generated azimuthal
magnetic field, helping to explain the usefulness
of classical induction scaling over much of the
parameter range. However, the resulting Lorentz
force cannot generally be represented as a purely
azimuthal drag: radial and meridional force
components become increasingly important in the
strongly coupled regime.

The vertical distribution of Ohmic dissipation
provides an additional distinction between weak
and strong magnetic coupling. The total Ohmic
power increases with temperature before approaching
saturation at approximately $2\times10^{20}\,\mathrm{W}$.
At the same time, dissipation becomes increasingly
concentrated toward the outer atmosphere.
Consequently, the absolute Ohmic power deposited
below sufficiently deep pressure levels reaches
a maximum near $1700\,\mathrm{K}$ and subsequently
decreases, even though the total dissipated power
remains high. This resolves the apparent difference
with \citet{Rogers2014}, who reported a maximum
in heating integrated below $10\,\mathrm{bar}$:
the temperature dependence of Ohmic dissipation
depends critically on the depth over which it
is integrated. Although the pressure ranges
and atmospheric structures differ between the
models, both studies indicate that increasing
magnetic coupling does not necessarily enhance
deep energy deposition.

\revv{The increasing asymmetry between the morning
and evening terminators (Fig.~\ref{fig:terminator})
is particularly interesting in light of the spatially
complex azimuthal Lorentz force discussed in Sect.~3.4,
which deviates substantially from the conventional
magnetic drag approximation. Our results thus suggest
that magnetic effects may manifest themselves in
transmission spectra not merely through a reduction
of the wind speed, but also through a redistribution
of the zonal flow with latitude and depth and an
enhanced asymmetry between the two terminators.
A quantitative assessment of these signatures, however,
requires dedicated calculations of synthetic
transmission spectra.}

Quantitative differences from previous MHD studies
remain, particularly in the amplitudes and vertical
structure of the atmospheric winds and induced
magnetic fields. These differences may reflect
the adopted thermal forcing, conductivity structure,
numerical diffusivities, and atmospheric domain.
\revv{Our systematic variation of electrical conductivity
at fixed background stratification and thermal forcing
allows us to isolate the transition from weak to
strongly nonlinear magnetic induction.}
Our models remain idealized, in particular through
their prescribed conductivity structure and simplified
thermal forcing. They are therefore intended to
isolate the dynamical consequences of magnetic
coupling rather than to predict the circulation
of individual planets. Further work should
investigate the sensitivity of the nonlinear
regime to conductivity variations, thermal
forcing, and the coupling between atmospheric
induction and the deeper planetary dynamo.
\revv{In particular, extending the model to include
an electrically conducting interior would allow
for a more realistic description of the global
current closure and magnetic coupling between
the atmosphere and the planetary interior.}

Overall, our simulations demonstrate that magnetic
coupling does not simply brake atmospheric winds.
It reorganizes the circulation, modifies the
geometry and strength of the induced magnetic
field, and redistributes Ohmic dissipation
vertically. Classical zonal-shear induction
scaling remains useful through much of the
intermediate regime when magnetic feedback
on the flow is included, but it fails to
predict the saturated high-temperature state.
Capturing this transition and its associated
three-dimensional momentum and energy
redistribution requires self-consistent
MHD treatment.

\section*{Acknowledgements}

The authors are grateful to J. Wicht and an anonymous reviewer for insightful discussions.

\section*{Data Availability}
The data underlying this article will be shared on reasonable request to the corresponding author.

\label{lastpage}
\bibliographystyle{mnras} 
\bibliography{HotJup} 

\end{document}